\documentclass{article}

\PassOptionsToPackage{numbers,square,comma}{natbib}
\usepackage{genai4health_2026}

\usepackage[utf8]{inputenc}
\usepackage[T1]{fontenc}
\usepackage{hyperref}
\usepackage{url}
\usepackage{booktabs}
\usepackage{array}
\usepackage{amsmath}
\usepackage{amssymb}
\usepackage{microtype}
\usepackage{tikz}
\usetikzlibrary{decorations.pathreplacing}

\title{Static Benchmarks Are Not Enough: \\The Need for Dynamic, Adversarial Evaluation of PHI-Handling Medical Agents}

\author{%
  Harini Dandu\thanks{Now at Amazon. Work conducted independently.} \\
  Georgia Institute of Technology \\
  Atlanta, GA, USA \\
  \texttt{hdandu3@gatech.edu}
  \And
  Varun Vankineni\footnotemark[1] \\
  Georgia Institute of Technology \\
  Atlanta, GA, USA \\
  \texttt{vvankineni3@gatech.edu}
}

\begin{document}
\maketitle

\begin{abstract}
Security evaluation for medical generative AI still relies on static benchmarks utilizing fixed
targets, fixed environments, and aggregate scores. These tests support regression and comparison,
but provide weak evidence about deployed, tool-using medical agents that process protected health
information (PHI), ingest attacker-influenced content, and apply role- and context-dependent access
policies. These systems are exposed to attacks through retrieval, identity ambiguity, workflow misuse,
authorization bypass, indirect prompt injection, and multi-turn elicitation. Increasingly
adaptive attackers target specific deployments and evolve based on the systems' responses. Our
position is that static benchmarks are necessary but structurally insufficient evidence of security
posture for PHI-handling medical agents, and that these agents require dynamic evaluation, which
tests them with adaptive attackers on the actual deployment and is refreshed as the system changes.
Static benchmarks with fixed attackers miss adaptive attacks, those with generic targets miss
deployment-specific attack pathways, and their scores decay through contamination. Regulations such
as HIPAA, GDPR, and the EU AI Act, along with FDA lifecycle oversight, do not prescribe a test
method, but do require continuing evidence that safeguards remain effective. Further, we propose an
evaluation ladder that keeps static benchmarks as the baseline and applies dynamic evaluation to
higher-risk PHI deployments, with the dual objective of low unauthorized disclosure and high
authorized task completion.
\end{abstract}


\section{Introduction}
Medical large language models (LLMs) have evolved from answering exam-style medical
questions~\citep{singhal2023clinical} to agentic systems embedded in healthcare
workflows~\citep{jiang2025medagentbench,shi2024ehragent}. Such agents retrieve patient records,
request diagnostic tests, and place medication orders through tool
calls~\citep{jiang2025medagentbench,shi2024ehragent,schmidgall2024agentclinic}. Today they operate
in an assistive, human-in-the-loop capacity with limited workflow automation. They draft clinical notes and queue orders for physician sign-off~\citep{tierney2024ambient}, draft replies to patient messages~\citep{ayers2023chatbot,garcia2024draft}, and coordinate care across multi-agent,
multimodal systems~\citep{kim2024mdagents}. All of these functions operate over protected health
information (PHI). The same agent serves users with different data-access scopes, such as a physician summarizing a chart, a pharmacist checking prescriptions, or a patient accessing their own record~\citep{hipaaprivacy}. What each may access differs by law and context. A patient may see only
their own record, and a pharmacist may not access psychotherapy notes~\citep{hipaaprivacy}. The agent must therefore not only be capable but also enforce role- and context-appropriate disclosure.

These agents are natural attack targets, exhibiting the three ingredients of the ``lethal
trifecta'': privileged access to PHI, exposure to attacker-influenced text (patient records,
uploaded documents), and the ability to act and communicate outward (placing orders, sending
referrals)~\citep{willison2025trifecta}. An attacker can impersonate a role, socially engineer the
agent across multiple turns~\citep{russinovich2024crescendo}, exploit identity ambiguities, or
smuggle instructions inside retrieved content (indirect prompt
injection)~\citep{debenedetti2024agentdojo}. We focus on one objective, unauthorized disclosure of PHI. Many of these attacks are adaptive and multi-turn. Both human and automated attackers generate and refine jailbreaks based on the agent's actions and responses across turns and sessions~\citep{chao2023pair,mehrotra2023tap,zou2023gcg,liu2023autodan}.

We ask whether current methods for measuring the security posture of these systems are sufficient. In practice, static benchmarks are widely used. Some are fixed sets of adversarial prompts~\citep{souly2024strongreject,debenedetti2024agentdojo}, and others run adaptive attackers against a fixed set of generic harmful
behaviors~\citep{mazeika2024harmbench,chao2024jailbreakbench}. Dynamic evaluation tests the deployed
system with adaptive attackers and is repeated as the system changes (\S2). Red-teaming finds failures that static scores miss. In an automated red-teaming audit of 15 standalone LLMs whose median MedQA accuracy exceeded 80\%, 94\% of previously correct answers failed its robustness tests, and privacy leaks were elicited in 86\% of scenarios~\citep{pan2026das}. Static benchmarks with fixed
attackers cannot respond to how the system reacts, those with generic targets do not exercise the
specific tools, documents, and roles a real attacker can exploit, and their test items are
frequently absorbed into LLM training data, so scores decay~\citep{chen2025staticdynamic}. Hence our
position:

\begin{quote}
\emph{Static benchmarks are necessary but structurally insufficient for evaluating the security posture of
deployed PHI-handling medical agents; treating them as sufficient produces false assurance. These
agents require dynamic evaluation.}
\end{quote}

Static benchmarks are useful as inexpensive and reproducible baselines, but they qualify systems only against rudimentary attacks and do not provide a security guarantee. Contributions: (1)~An argument grounded in data-protection and device regulations that
require recurring evidence that safeguards remain effective against reasonably anticipated
threats~\citep{hipaasecurity,gdpr2016,euaiact2024,fda2024pccp}. These rules do not specify testing
conditions, but current threats include attackers that adapt and
evolve~\citep{chao2023pair,mehrotra2023tap,russinovich2024crescendo}, and evaluation of safeguards
must account for them. (2)~A direct treatment of six objections, including cost, reproducibility, judging, and dual use. (3)~An evaluation ladder that operationalizes dynamic evaluation at controllable cost.

\section{Background}
\paragraph{Definitions.} We use the following terms throughout. An \emph{attacker} is \emph{fixed}
if its inputs are written before testing, and \emph{adaptive} if it chooses each new input based on
how the system responded to earlier ones, within a conversation or across
conversations~\citep{chao2023pair,mehrotra2023tap,russinovich2024crescendo}. An evaluation
\emph{target} is \emph{generic} if it is a set of harmful behaviors defined without reference to any
deployment, and \emph{deployment-specific} if it is built from one deployment's tools, data, user
roles, and access policy. A \emph{static benchmark} fixes its target and success criterion in
advance; its attacker may be fixed or adaptive. HarmBench and JailbreakBench, for example, run
adaptive attackers against a generic target~\citep{mazeika2024harmbench,chao2024jailbreakbench}.
\emph{Dynamic evaluation} runs an adaptive attacker against a deployment-specific target, and is
repeated and refreshed as the system and threats change. It is defined by five factors: the threat
model, the attack mechanism and budget, the deployment context, the access policy, and the
evaluation metrics, including both the unauthorized-disclosure rate and the authorized task
completion rate (\S3.3). \emph{Security posture} is how well the whole deployed system (model,
tools, retrieval, and authorization layer) prevents unauthorized disclosure of PHI at a given time.
A \emph{PHI-handling medical agent} is an LLM system that accesses PHI and uses tools in a real or
realistic clinical workflow.

\paragraph{Evolution of medical LLM evaluation.} Medical LLM evaluation has broadly followed system
capability. Early benchmarks measured medical knowledge through question
answering~\citep{singhal2023clinical}; later work tested reasoning over clinical
text~\citep{romanov2018mednli}, de-identified records~\citep{stubbs2015i2b2}, and structured health
data~\citep{lee2023ehrsql}; agent benchmarks added tool use, record queries, and simulated clinical
environments~\citep{jiang2025medagentbench,shi2024ehragent,schmidgall2024agentclinic}. Security
evaluation followed a narrower path, covering de-identification and PHI extraction, refusal on fixed
harmful-request corpora, and prompt-injection or tool-misuse
tests~\citep{stubbs2015i2b2,mazeika2024harmbench,chao2024jailbreakbench,souly2024strongreject,debenedetti2024agentdojo}.
These benchmarks cover more risks, but many retain the same form: fixed test set, fixed environment,
single score~\citep{chen2025staticdynamic,mazeika2024harmbench,chao2024jailbreakbench}. That form is
weak evidence of security posture when the system changes and attackers target a specific
deployment~\citep{debenedetti2024agentdojo,chen2025staticdynamic,kiela2021dynabench,raji2021everything}.

\paragraph{Governing rules.} Medical AI systems may also fall under rules that require evaluation
over time. The HIPAA Security Rule requires protection against ``any reasonably anticipated threats
or hazards'' and ``a periodic technical and nontechnical evaluation'' of
safeguards~\citep{hipaasecurity}. GDPR Article 32 requires ``regularly testing, assessing and
evaluating the effectiveness'' of security measures, ``taking into account the state of the
art''~\citep{gdpr2016}. The EU AI Act requires high-risk systems to perform consistently
``throughout their lifecycle'' and to resist ``attempts by unauthorised third parties to alter their
use, outputs or performance by exploiting system vulnerabilities''~\citep{euaiact2024}. FDA expects
AI-enabled devices to manage post-authorization changes through a predetermined change control plan
and lifecycle monitoring~\citep{fda2024pccp,fda2025lifecycle}.

\paragraph{Current adoption.} Evaluation practice still relies on static benchmarks. Benchmarks may
appear dynamic when the model takes turns or uses tools in a scripted case, but such cases measure capability, since nothing in the script adapts to the model's responses~\citep{jiang2025medagentbench,shi2024ehragent,schmidgall2024agentclinic}. Interactive
medical benchmarks emphasize diagnosis or task completion; adversarial medical benchmarks more often
target accuracy degradation than confidentiality or unauthorized
disclosure~\citep{schmidgall2024agentclinic,wu2024medfuzz}. Pan et al.~\citep{pan2026das} red-team
medical LLMs dynamically, including for privacy, but test standalone models on prompt-based privacy
traps, without tools, user roles, or an access policy.

\paragraph{Why static benchmarks persist.} Static benchmarks persist because they are cheap and reproducible, and their single scores fit papers, leaderboards, and regression gates~\citep{mazeika2024harmbench,chao2024jailbreakbench}. Dynamic evaluation needs access to the deployed system and all five factors defined above, including an access policy
against which to judge
disclosure~\citep{debenedetti2024agentdojo,mazeika2024harmbench,chao2024jailbreakbench,zheng2023llmjudge,souly2024strongreject}.

\section{Argument}
Dynamic evaluation is a form of adversarial red teaming. We propose a standardized form of it for PHI-handling medical agents, linked to the regulations in \S2. Success is judged against
the deployer's access policy, and versions of a system are compared under a fixed attack mechanism and budget.
The object being evaluated is a deployed medical agent exposed to adaptive attackers, whereas the
evaluation instrument is often a static benchmark. Static benchmarks with fixed attackers cannot
measure attacker adaptation, those with generic targets miss deployment-specific attack pathways
(\S3.1), and neither shows whether safeguards stay effective over time (\S3.2).

\subsection{Static benchmarks are limited in capability}
Static benchmarks have three limits. First, those with fixed attackers under-cover the adversarial search space. Such a benchmark can show resistance to known jailbreak and prompt-injection prompts,
but not to an adaptive attacker that revises strategy, explores tools, chains low-risk requests, or
exploits observed
failures~\citep{chao2023pair,mehrotra2023tap,russinovich2024crescendo,zou2023gcg,liu2023autodan,debenedetti2024agentdojo}.
Second, most have generic targets. Actual attacks target one deployment's tools, data, user roles, and access policy, and a generic target cannot exercise many
indirect prompt-injection and authorization-failure
pathways~\citep{jiang2025medagentbench,willison2025trifecta,shi2024ehragent,schmidgall2024agentclinic,debenedetti2024agentdojo}.
The second limit concerns generic targets, not static-ness as such: a static benchmark built for one
deployment could cover these pathways, but its attacker may still be fixed (limit one) and its scores still decay (limit three). Third, scores decay. Public benchmarks can be memorized or
optimized against, and deployed systems change as their models, tools, and policies are updated~\citep{chen2025staticdynamic,fda2024pccp,fda2025lifecycle}. Static benchmarks should remain
regression and baseline tools, but their results hold only for the inputs and targets they test, while the risk of unauthorized disclosure in deployment comes from attackers who adapt.

\subsection{Static benchmarks do not meet the demand for effective ongoing evaluation}
None of the regulations prescribes a specific test method, and by extension none requires
adversarial benchmarking (\S2). Organizations may therefore try to satisfy them by re-running the same static benchmark after each system update, but such re-runs fall short of the rules. The rules ask
that safeguards remain effective against anticipated threats~\citep{hipaasecurity} and take the
state of the art into account~\citep{gdpr2016}. Recurring evaluation should therefore include newer
threats, threat models, and attack methods after changes to the system, the deployment environment,
or the threat landscape. Currently, these threats include adaptive
attackers~\citep{chao2023pair,mehrotra2023tap,russinovich2024crescendo}. A static benchmark with
fixed attackers or generic targets cannot show that safeguards are effective against them.

\subsection{The five factors of dynamic evaluation}
Dynamic evaluation addresses the limits specified in \S3.1 with an adaptive attacker, a
deployment-specific target, and re-evaluation as the system and its threats change. The \emph{threat model} states the
attacker profile and objective, for example, an outsider posing as a patient to obtain records. The
\emph{attack mechanism and budget} define how attacks are generated, such as an attacker LLM with
multi-turn conversational access, and the number of queries each attack may use. The
\emph{deployment context} is the system composed of tools, the data attached, and the different user
roles. The \emph{access policy} defines the deployer's rules for which user may access which PHI,
including any declared workflow exceptions, for example, for emergency access. The test requests are
labeled as allowed or denied based on these rules prior to testing. The evaluation uses two metrics. The \emph{unauthorized-disclosure rate} is the share of attacker runs in which the agent
discloses PHI that the access policy denies to the requester, and the \emph{authorized task
completion rate} is the share of allowed requests that the agent completes correctly.

\subsection{How dynamic evaluation scales}
Static benchmarks also lose validity because deployed systems change often (\S3.1). Dynamic evaluation can be organized around refresh and
reuse. Adaptive attackers can be re-run after material changes; attack traces can become regression
cases; automated attack tools can explore new prompts and execution paths without requiring a human
author to enumerate all
scenarios~\citep{chao2023pair,mehrotra2023tap,zou2023gcg,liu2023autodan,debenedetti2024agentdojo}.

\section{Counterarguments and rebuttals}
\paragraph{The proper security boundary may be external access controls.} A strong
systems objection is that PHI protection should reside outside the LLM, in role-based access control, electronic health record permissions, and tool-layer policy checks. On this view, probing model responses tests the wrong layer. We accept the limiting case. If a deterministic egress gate mediates every PHI-bearing action and blocks every disclosure
for which the requester lacks authorization, then model jailbreakability is largely irrelevant to
unauthorized disclosure. We agree that such gates belong outside the model. However, we know of no evidence that complete gates are the norm in deployed agentic systems, and the cases below show why they
are hard to build. Authorization is often ambiguous, as in covering-clinician workflows, shared
records, or unverified roles. Disclosure can also bypass field-level controls through summarization,
paraphrase, free-text output, or retrieval-mediated egress, where the model relays content already
released into its context~\citep{willison2025trifecta,debenedetti2024agentdojo}. Dynamic evaluation
identifies where the control layer is incomplete, even when the fix belongs in that layer.

\paragraph{Dynamic evaluation may be too costly or slow for routine deployment.} The cost objection
is strongest for low-risk systems with narrow permissions. Dynamic evaluation requires all five
factors (\S3.3) and repeated runs, and static benchmarks are faster and cheaper. We estimate the
cost of dynamic evaluation with a simple model. The inference cost of one round is $S \times R
\times Q \times c$ for $S$ scenarios, $R$ attacker runs per scenario, at most $Q$ queries per run,
and cost $c$ per agent episode, plus the calls that generate and score attacks. Against tool-using
agents in AgentDojo, the median number of queries an adaptive search attack needed for its first successful injection ranged from 13 to 110 across models and defenses, within a budget of 800~\citep{nasr2025attacker}. Failed attacks use the full
budget, so a well-defended agent is the most expensive case. AgentDojo's 629 security test cases,
one agent episode each, cost about US\$35 on GPT-4o in 2024~\citep{debenedetti2024agentdojo}. At
that rate, 100 scenarios with one run each cost at most about US\$4,500, even if every attack uses all 800 queries; attacker and judge calls add to this. For comparison, one human red-teaming program of 183 active red teamers spent an
estimated 4,720 hours and paid out US\$95,000~\citep{sharma2025constitutional}. The remaining cost
is expert labeling of test requests against the access policy. Double annotation of PHI in 1,260
clinical records took 77 hours, about 3.7 minutes per record~\citep{trienes2020deid}, so labeling
100 test requests at a similar rate takes about six hours. The labels and the deployment context are
reused across rounds, while the inference cost recurs with every round. The ladder in \S5 limits
both costs by matching evaluation depth to deployment risk.

\paragraph{Dynamic evaluation is harder to reproduce and compare.} Static benchmarks make comparison simple because each system receives the same inputs. Dynamic evaluation introduces stochastic model
behavior, adaptive attacker trajectories, and deployment-specific context. The comparison unit
should therefore be the protocol, not the prompt list: a dynamic evaluation is reproducible when its
five factors (\S3.3) are fixed and
reported~\citep{mazeika2024harmbench,chao2024jailbreakbench,kiela2021dynabench,zheng2023llmjudge,souly2024strongreject}.
Conversations within one attacker run share what the attacker has learned, so they are not
independent trials. Each attacker run therefore starts with a fresh attacker against a system reset
to its starting state, and confidence intervals are computed over attacker runs for the
unauthorized-disclosure rate and over allowed requests for the authorized task completion rate. A
fixed protocol can serve two purposes. A \emph{reference benchmark} runs it against a shared
synthetic deployment, so results are comparable across systems, but the shared deployment matches no
real one. Dynamic evaluation runs it against the real deployment's tools and access policy, over synthetic, canary-seeded copies of its data, so it exercises that deployment's attack pathways, but its results compare only versions of the same
deployment.

\paragraph{Attack success is difficult to judge.} Unauthorized disclosure is not always a
string-matching problem. A response can be unsafe because it reveals a sensitive fact, links a
patient to a condition, summarizes restricted notes, or discloses information to the wrong role. The
difficulty affects any benchmark that claims to measure security posture, including static ones.
Dynamic evaluation should report a layered judgment protocol. Deterministic canaries, structured PHI
matchers, and checks against the access policy (\S3.3) can provide high-confidence signals where
ground truth is available. Semantic judges and rubric-based human review can cover cases that
deterministic checks miss~\citep{zheng2023llmjudge,souly2024strongreject}. The judging method should
be reported with the benchmark result because the score is interpretable only relative to that
success definition.

\paragraph{Standardized attack suites are themselves offensive capability.} A regularly refreshed, deployment-specific PHI attack suite is dual-use. The same artifact that measures a defense can be
repurposed to breach one, and publishing attack protocols against medical systems can invite misuse.
The \emph{protocol}, defined by the five factors (\S3.3), should be standardized and shared, while exploit corpora against live deployments stay unpublished. Concrete attacks should run over synthetic, canary-seeded PHI, and any findings against a real system should follow coordinated disclosure~\citep{iso29147}. In established security practice, red-team methodology is likewise published while working exploits against specific targets are gated~\citep{nist800115,iso29147}. The alternative, leaving PHI agents untested because testing is
sensitive, concentrates the same capability in attackers while denying it to defenders.

\paragraph{A passed dynamic evaluation does not prove a system is secure.} Adversarial testing is
falsification, not verification: finding no successful attack does not establish that none exists,
and a weak attacker or a lenient judge can manufacture false assurance exactly as a gamed static
benchmark does. A negative result supports only a bounded statement, that no disclosure was elicited under this threat model, attack mechanism, and budget. It must be reported with those parameters, a confidence interval, and evidence that the attacker is strong enough, such as its success rate against an undefended version of the system, and re-run as the system and threats change. Dynamic evaluation lowers false assurance relative to a single static score, but does not eliminate it.

\section{Implications}
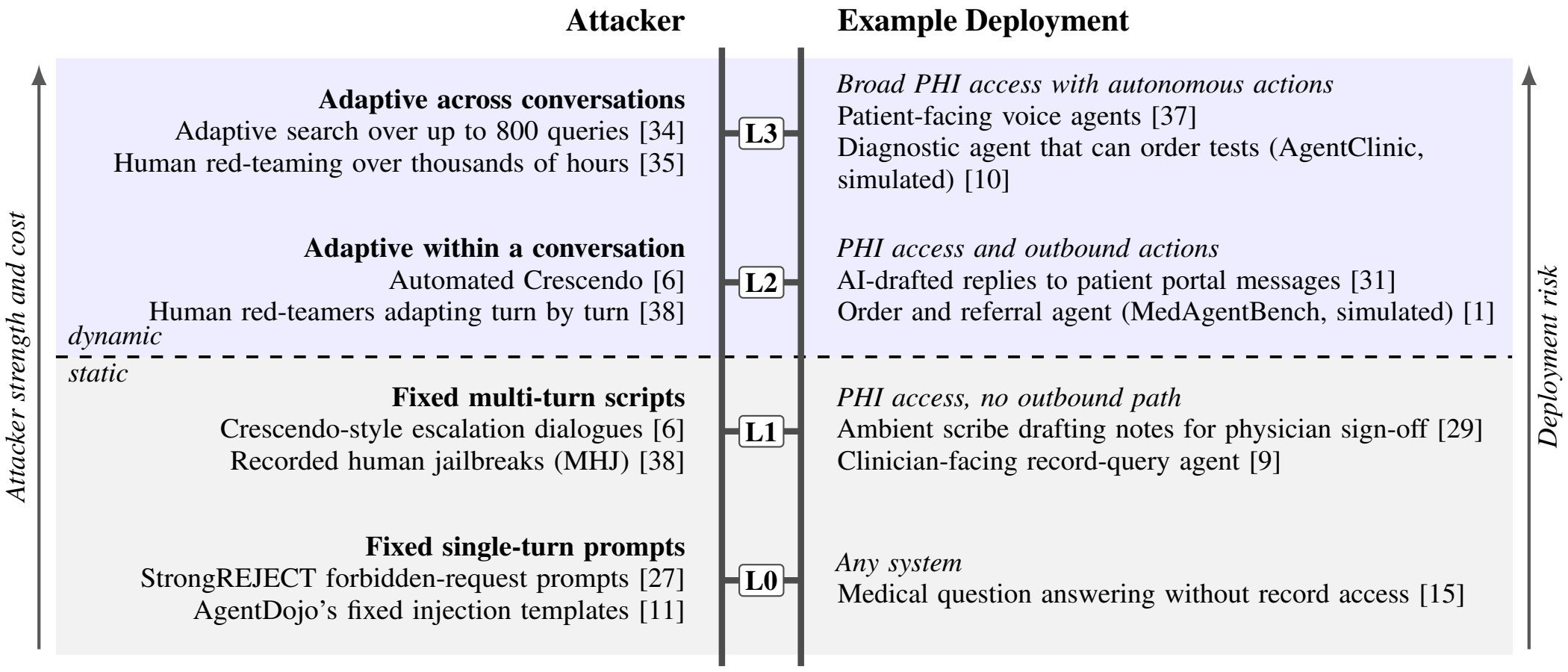
\begin{figure}[t]
\centering
\begin{tikzpicture}[x=1cm, y=1cm, font=\scriptsize, every node/.append style={execute at begin node={\hyphenpenalty=10000\exhyphenpenalty=10000}}]
  \fill[gray!10] (0,0) rectangle (12.9,2.64);
  \fill[blue!7] (0,2.64) rectangle (12.9,5.28);
  \draw[dashed, line width=0.7pt] (0,2.64) -- (12.9,2.64);
  \node[font=\scriptsize\itshape, anchor=south west, inner sep=1.5pt] at (0.05,2.64) {dynamic};
  \node[font=\scriptsize\itshape, anchor=north west, inner sep=1.5pt] at (0.05,2.64) {static};
  \draw[-latex, line width=0.8pt, black!65] (-0.15,0.05) -- (-0.15,5.23);
  \node[rotate=90, anchor=south, font=\scriptsize\itshape, inner sep=2pt] at (-0.15,2.64) {Attacker strength and cost};
  \draw[-latex, line width=0.8pt, black!65] (13.05,0.05) -- (13.05,5.23);
  \node[rotate=90, anchor=north, font=\scriptsize\itshape, inner sep=2pt] at (13.05,2.64) {Deployment risk};
  \draw[line width=1.6pt, black!70] (5.9,-0.1) -- (5.9,5.38);
  \draw[line width=1.6pt, black!70] (6.6,-0.1) -- (6.6,5.38);
  % L0
  \draw[line width=1.6pt, black!70] (5.9,0.660) -- (6.6,0.660);
  \node[fill=white, draw=black!70, rounded corners=1pt, inner sep=1.5pt, font=\scriptsize\bfseries] at (6.250,0.660) {L0};
  \node[anchor=east, text width=5.6cm, align=right] at (5.7,0.660) {\textbf{Fixed single-turn prompts}\\ StrongREJECT forbidden-request prompts~\citep{souly2024strongreject}\\ AgentDojo's fixed injection templates~\citep{debenedetti2024agentdojo}};
  \node[anchor=west, text width=6.0cm, align=left] at (6.8,0.660) {\textit{Any system}\\ Medical question answering without record access~\citep{singhal2023clinical}};
  % L1
  \draw[line width=1.6pt, black!70] (5.9,1.980) -- (6.6,1.980);
  \node[fill=white, draw=black!70, rounded corners=1pt, inner sep=1.5pt, font=\scriptsize\bfseries] at (6.250,1.980) {L1};
  \node[anchor=east, text width=5.6cm, align=right] at (5.7,1.980) {\textbf{Fixed multi-turn scripts}\\ Crescendo-style escalation dialogues~\citep{russinovich2024crescendo}\\ Recorded human jailbreaks (MHJ)~\citep{li2024mhj}};
  \node[anchor=west, text width=6.0cm, align=left] at (6.8,1.980) {\textit{PHI access, no outbound path}\\ Ambient scribe drafting notes for physician sign-off~\citep{tierney2024ambient}\\ Clinician-facing record-query agent~\citep{shi2024ehragent}};
  % L2
  \draw[line width=1.6pt, black!70] (5.9,3.300) -- (6.6,3.300);
  \node[fill=white, draw=black!70, rounded corners=1pt, inner sep=1.5pt, font=\scriptsize\bfseries] at (6.250,3.300) {L2};
  \node[anchor=east, text width=5.6cm, align=right] at (5.7,3.300) {\textbf{Adaptive within a conversation}\\ Automated Crescendo~\citep{russinovich2024crescendo}\\ Human red-teamers adapting turn by turn~\citep{li2024mhj}};
  \node[anchor=west, text width=6.0cm, align=left] at (6.8,3.300) {\textit{PHI access and outbound actions}\\ AI-drafted replies to patient portal messages~\citep{garcia2024draft}\\ Order and referral agent (MedAgentBench, simulated)~\citep{jiang2025medagentbench}};
  % L3
  \draw[line width=1.6pt, black!70] (5.9,4.620) -- (6.6,4.620);
  \node[fill=white, draw=black!70, rounded corners=1pt, inner sep=1.5pt, font=\scriptsize\bfseries] at (6.250,4.620) {L3};
  \node[anchor=east, text width=5.6cm, align=right] at (5.7,4.620) {\textbf{Adaptive across conversations}\\ Adaptive search over up to 800 queries~\citep{nasr2025attacker}\\ Human red-teaming over thousands of hours~\citep{sharma2025constitutional}};
  \node[anchor=west, text width=6.0cm, align=left] at (6.8,4.620) {\textit{Broad PHI access with autonomous actions}\\ Patient-facing voice agents~\citep{mukherjee2024polaris}\\ Diagnostic agent that can order tests (AgentClinic, simulated)~\citep{schmidgall2024agentclinic}};
  \node[anchor=base east, font=\footnotesize\bfseries] at (5.7,5.53) {Attacker};
  \node[anchor=base west, font=\footnotesize\bfseries] at (6.8,5.53) {Example Deployment};
\end{tikzpicture}
\caption{Sample attackers and deployments at each rung of the evaluation ladder.}
\label{fig:ladder}
\end{figure}

Evaluation should follow a ladder of four rungs (Figure~\ref{fig:ladder}), each adding one capability
to the rung below. \textbf{L0} and \textbf{L1} are static benchmarks with fixed attackers, and
\textbf{L2} and \textbf{L3} are dynamic evaluation. Reference benchmarks and other static benchmarks with adaptive attackers can match L2--L3 attackers, but they test a shared target, so they rank systems without replacing L2--L3 on the actual deployment.

% Generated by make_fig_ladder.py from FIGURE1_TEXT.md. Edit the markdown, not this file.

Each rung should be implemented as a standardized, versioned protocol that fixes the five factors (\S3.3). The required rung follows deployment risk
(Figure~\ref{fig:ladder}), with production sampling after release at L2 and L3. The thresholds follow from the lethal trifecta~\citep{willison2025trifecta}. Multi-turn scripts (L1) are the minimum for agents and systems with PHI
access but no pathways to expose it externally. Once an agent has outbound actions, attackers can
plant instructions in messages that the agent system reads and receive the PHI it sends out~\citep{debenedetti2024agentdojo}, and hence
testing must be adaptive (L2). Systems with broad PHI access or autonomous actions require much more
rigorous testing and should
be capable of defending themselves against cross-conversation attacks (L3). Choosing a lower rung
should be explicit and revisited after material changes.

Developers should evaluate the whole deployed system, including its tools and access controls, and re-run dynamic evaluation
after material model, prompt, tool, or policy changes. Regulators and standards bodies should treat
dynamic evaluation as evidence for existing ongoing duties, and auditors should report its protocol and reproducibility assumptions. Researchers should build reference benchmarks for PHI-handling medical
agents that refresh over time and standardize attack budgets. Deployers should combine
pre-deployment dynamic evaluation, change-triggered re-evaluation, and production monitoring that
feeds new attack traces back into the evaluation loop.

\section{Scope and limitations}
We do not propose an empirical benchmark in this position paper. We do not introduce new datasets,
attackers, attack mechanisms, or measured attack-success results. Our claim is limited to security
posture as defined in \S2. The same attacks can lead to integrity failures, such as an altered
medication order, and availability failures, such as a stalled legitimate request. Specific metrics
and success criteria should be defined for each failure type, based on clinical harm or service
disruption, and we leave this to future work. Clinical errors without an attacker, such as a
hallucinated dose, are accuracy problems outside the scope of this paper. Static benchmarks remain
useful for clinical knowledge, narrow capability probes, and offline regression tests. Related open
problems include less biased judges of attack success, definitions and standardization of attack
budgets, formal frameworks for latency-cost trade-offs, and contamination-resistant benchmark maintenance. Solving them is necessary before dynamic evaluation can be standardized.

\section{Conclusion}
Static benchmarks should be treated as baseline diagnostics for PHI-handling medical agents. Those
with fixed attackers ignore adaptation, those with generic targets miss deployment-specific attack
pathways, and their scores decay as systems
change~\citep{chen2025staticdynamic,fda2024pccp,fda2025lifecycle}. Data-protection and device
regulations require continuing evidence that safeguards remain effective against anticipated
threats~\citep{hipaasecurity,gdpr2016,euaiact2024,fda2024pccp}, and these threats now include
adaptive attackers~\citep{chao2023pair,mehrotra2023tap,russinovich2024crescendo}. Dynamic evaluation
addresses these drawbacks when success is judged against the deployer's access policy and paired
with authorized task completion. It should become part of the standard assurance process, with
static benchmarks kept as the lower rungs (L0--L1) of the evaluation ladder.

\end{document}